\documentclass[a4paper,11pt]{article}
\pdfoutput=1
\usepackage{jcappub}
\usepackage[utf8]{inputenc}
\usepackage[normalem]{ulem}
\usepackage{placeins}
\usepackage{mathrsfs}
\usepackage{color}
\usepackage{pbox}
\usepackage{array,multirow,makecell}
\usepackage{natbib}
\usepackage{lipsum}
\usepackage{appendix}
\allowdisplaybreaks
\usepackage{xcolor}
\usepackage[normalem]{ulem}
\usepackage{wasysym}

\newcommand{\lsim}[1]{\lesssim}

\makeatletter
\gdef\@fpheader{}
\makeatother

\newcommand{\diff}{\mathop{}\!\mathrm{d}}

\usepackage{orcidlink}

\begin{document}
\title{Bremsstrahlung Flashes from Captured Protons as a Probe of Compact Dark Stars}

\author[]{Sourav Gope~\orcidlink{0000-0003-1165-9452},}
\emailAdd{sourav@phy.iitkgp.ac.in}

\author[]{Tirtha Sankar Ray~\orcidlink{0000-0002-2085-7429}}
\emailAdd{tirthasankar.ray@gmail.com}
\affiliation[]{\textit{Department of Physics, Indian Institute of Technology Kharagpur, Kharagpur 721302, India}}

\abstract{
Dissipative, self-interacting dark matter can collapse into compact dark stars, containing an extremely hot stellar core. We study the diffuse X-ray and $\gamma$-ray emission from a cosmological population of dark stars, in which captured ambient protons are heated in the core and produce a bremsstrahlung flash. This emission competes with the loss of dark matter from the stellar envelope, which we treat as a parametrized, conduction-limited heat loss. The resulting constraints on the fraction of dark matter confined within compact dark stars are competitive with microlensing limits.  For a dark matter mass of 100 MeV, we find this fraction is constrained to be below $3\times10^{-5}$ from diffuse X-ray and soft $\gamma$-ray measurements at HEAO-1, Swift/BAT, SMM and COMPTEL.
}

\maketitle

\section{Introduction}
\label{sec:intro}
The precise nature of dark matter (DM) remains one of the most profound unresolved questions in modern astrophysics and cosmology \cite{Planck:2018vyg}. Apart from the presence of particulate  DM in the form of a diffuse halo in virialized galaxies, it can also collapse under its own gravity and form compact objects \cite{Gurian:2022nbx,Buckley:2024eoe}. The collapse of an overdense DM region can be halted by quantum degeneracy pressure, leading to compact objects such as fermion stars \cite{Narain:2006kx}. For bosonic DM, the star may be  supported against gravity by similar  quantum pressure, which, however, limits the allowed stellar mass to a tiny $M_{\rm max}\sim M_{\rm Pl}^2/m_\chi$ \cite{Kaup:1968zz,Ruffini:1969qy}. A repulsive self-interaction is required to support more massive bosonic stars \cite{Colpi:1986ye}. Interestingly, such self-interactions have also been invoked to address small-scale structure problems such as the core-cusp problem \cite{Spergel:1999mh,Tulin:2017ara}, although the role of baryonic processes remains debated \cite{Bullock:2017xww}. Conversely, observations of merging galaxy clusters limit the self-interaction cross section \cite{Markevitch:2003at,Clowe:2006eq,Randall:2008ppe}. In this article we study the diffuse X-ray and $\gamma$-ray signal from a cosmological population of such  bosonic dark stars, supported by repulsive self-interactions, in which the radiated photons are produced by bremsstrahlung from the protons captured by these stars.

During the matter-dominated era, DM halos are formed through gravitational collapse and with an efficient dissipative cooling mechanism, these dense DM structures can further contract to form compact dark stars (DSs) \cite{Chang:2018bgx,Gurian:2022nbx,Bramante:2023ddr}. Such DSs are compact, DM-dominated objects, distinct from the early-universe stars powered by DM annihilation \cite{Spolyar:2007qv,Freese:2015mta}. Once DM is confined within a compact DS, its detection through conventional direct and indirect searches can become challenging.  However, these compact dark stars are expected to  gravitationally capture ambient protons and electrons from the interstellar medium (ISM) if a sizeable interaction of dark matter with the visible sector exists \cite{Gould:1987ir}. The captured baryons lose energy through collisions, thermalize, and form a dense core within the dark star that emits photons through bremsstrahlung \cite{Kamenetskaia:2022lbf}. Remaining agnostic about the details of the formation history of the DS, we model the thermal evolution from its hot birth to an eventual rapid cooling through a photon flash driven by captured proton bremsstrahlung. In addition to photon cooling, we consider the dissipation of the core energy through the loss of DM particles from its envelope, via a wind driven by the heating of the envelope through collisions with the hot core, similar to Parker winds in the solar corona \cite{Parker:1958zz, Parker1964II}, and via Jeans evaporation  which increasingly dominates over the wind as the star cools~\cite{Chamberlain1963, Watson1981}. The evaporation of captured protons during the early phases of evolution and possible  dark radiation provide additional channels of heat loss. We  find that  the photon burst is confined to a brief early phase in the life of a DS.  The cumulative contribution of such a population of extragalactic DSs to the diffuse X-ray and $\gamma$-ray radiation observed on Earth is used as a handle to probe the dark stars. A closely related signal arises for mirror stars, where captured Standard Model matter forms a hot nugget in the core which emits X-rays \cite{Curtin:2019lhm,Curtin:2019ngc,Armstrong:2023cis}; unlike those, the dark stars considered here have no internal energy supply  and the radiation is sourced from the remnant thermal energy generated during its formation.  Our approach  is  complementary to the  study of diffuse radiation produced when moving dark boson stars accelerate ionized baryons in the ISM through a DM--nucleon potential \cite{Acevedo:2022gug}, and to the energy injection by DM annihilation inside compact DSs, which has been considered for the 21-cm signal \cite{BetancourtKamenetskaia:2025irn}.

We parametrize the fraction of the total DM abundance confined in DSs by $f_{\rm DS}$ and provide bounds on it  by requiring that the emission from the extragalactic population remains below the photon flux measured by the observational surveys COMPTEL, HEAO-1, Swift/BAT, SMM, EGRET, and Fermi-LAT \cite{Essig:2013goa}. We also incorporate constraints from the OGLE microlensing survey \cite{Mroz:2025xbl,Hawkins:2025mlo}, which provide complementary limits on compact DSs. We find that the X-ray and $\gamma$-ray bound is stronger than the OGLE limit between $0.02\lesssim m_\chi\lesssim 0.25$~GeV and reaches as low as $f_{\rm DS}\lesssim 3\times10^{-5}$ at $m_\chi\simeq0.1$~GeV, for a proton capture rate one order of magnitude below the geometric limit. Inclusion of known astrophysical contribution  \cite{Ueda:2014tma,Gilli:2006zi} to the diffuse background  would further squeeze the  space available for DS contribution implying that the bounds presented remain conservative.

The remainder of this paper is organized as follows. Section~\ref{sec:DS_formation} discusses the theoretical framework, formation mechanism and physical properties of DSs. Section~\ref{sec:Baryon_capture} presents the calculation of the baryonic matter capture rate. In Section~\ref{sec:Thermal_evolution}, we investigate the thermal evolution of the stellar core, accounting for the competing contributions from dark and ordinary photon emission. Section~\ref{sec:DS_distribution} describes the cosmological distribution of DSs, and Section~\ref{sec:EG_spectrum} presents the resulting diffuse photon spectrum and its comparison with observational background measurements. Finally, we summarize our results and present our conclusions in Section~\ref{sec:conclusion}.


\section{Dark Star formation, structure and temperature}
\label{sec:DS_formation}
The formation of a compact dark star from a diffuse dark matter halo requires both an initial dissipative channel to drive the collapse and a mechanism which finally halts it. Without sufficient cooling, the heat generated by virialization can prevent the DM cloud from contracting further. Dissipative dark sectors with a light mediator are well studied, e.g.\ atomic DM \cite{Kaplan:2009de,Cyr-Racine:2012tfp}, mirror DM \cite{Foot:2004wz,Foot:2014mia,Foot:2014uba}, partially dissipative DM \cite{Fan:2013yva} and asymmetric DM coupled to a light dark photon \cite{Petraki:2014uza}. In this work, we remain agnostic about the microscopic process responsible for the initial heat dissipation and assume that it brings the cloud to degeneracy. The degenerate cloud then relaxes into a boson star by gravitational cooling. This process leads to the formation of a Bose-Einstein condensate (BEC) in the stellar core, surrounded by a non-degenerate thermal envelope, from which the excess energy is carried away by the ejected field \cite{Seidel:1993zk,Schunck:2003kk}.

The dark sector is modeled as a complex scalar field \cite{Colpi:1986ye,Kamenetskaia:2022lbf},
\begin{equation}
    \mathcal{L}=\partial_\mu\chi^\ast\partial^\mu\chi-m_\chi^2|\chi|^2-\lambda|\chi|^4  ,
    \label{eq:Lagrangian}
\end{equation}
where $\sigma_{\chi\chi}=\lambda^2/(8\pi m_\chi^2)$ is the cross section of the  repulsive self-interaction that eventually halts the collapsing DS \cite{Buckley:2009in,Chang:2018bgx,Kamenetskaia:2022lbf}. The scalar field carries a conserved $U(1)_\chi$ number under which $\chi$ is the lightest stable state. The symmetric component is assumed to have annihilated in the early universe before BBN, leaving an asymmetric relic density. Consequently, there is no DM annihilation in the halos or inside the star, which also avoids the CMB limits on the annihilation of sub-GeV DM \cite{Planck:2018vyg}.

For a self-interacting condensate in the strong-coupling (Thomas-Fermi) limit, the equation of state is given by $P=\rho_0/9\big[(1+3\rho/\rho_0)^{1/2}-1\big]^2$ with $\rho_0\propto m_\chi^4/\lambda$~\cite{Colpi:1986ye}. The mass $(M_{\rm DS})$, radius $(R_{\rm DS})$ and core density $(\rho_{\rm core})$ of the star are governed by the Tolman-Oppenheimer-Volkoff (TOV) equations and can be written as~\cite{Kamenetskaia:2022lbf}:
\begin{align}
    M_{\mathrm{DS}} &\simeq 0.46\,M_\odot\,\sqrt{\lambda}
        \left( \frac{1\,\mathrm{GeV}}{m_\chi} \right)^{2} M_*(\rho_{*c}) , \nonumber \\
    R_{\mathrm{DS}} &\simeq 0.68\,\mathrm{km}\,\sqrt{\lambda}
        \left( \frac{1\,\mathrm{GeV}}{m_\chi} \right)^{2} X_*(\rho_{*c}) , \nonumber \\
    \rho_{\mathrm{core}} &\simeq \frac{2.9 \times 10^{18}\,\mathrm{g/cm}^3}{\lambda}
        \left( \frac{m_\chi}{1\,\mathrm{GeV}} \right)^{4} \rho_{*c} ,
    \label{eq:Mass_radius_DS}
\end{align}
Here, $M_*$ and $X_*$ are dimensionless mass and radius parameters obtained by solving the relativistic Einstein-Klein-Gordon equations for a given dimensionless core density, $\rho_{*c}$ \cite{Colpi:1986ye,Kamenetskaia:2022lbf}. On the stable branch ($\rho_{*c} \le 0.127$), a typical benchmark mass $M_* = 0.20$ gives $X_* = 1.62$ and $\rho_{*c} = 0.0525$. Since the mass and radius have the same scaling with $\sqrt{\lambda}\,m_\chi^{-2}$, their ratio does not depend on either parameter. The resulting compactness parameter remains broadly fixed across a stellar configuration given by $\mathcal{C}\equiv G M_{\rm DS}/R_{\rm DS}c^2\approx 0.124.$ The quartic coupling ($\lambda$) is constrained by observations of DM self-interactions and must satisfy the cluster bound $\sigma_{\chi\chi}/m_\chi\lesssim 1~{\rm cm^2/g}$ \cite{Markevitch:2003at,Randall:2008ppe}. Taking into account perturbativity, unitarity and the bound from galaxy clusters, we set the self-interaction coupling to its maximum value given by
\begin{equation}
    \lambda(m_\chi)=\min\left[4\pi,\,4\pi\left(\frac{m_\chi}{111~{\rm MeV}}\right)^{3/2}\right]~~.
    \label{eq:lambda}
\end{equation}
For the DS supported by its self-interaction, the birth temperature of the core can be related to the virial temperature,
\begin{equation}
    k_B T_{0} = \kappa\,\frac{G M_{\mathrm{DS}} m_\chi}{R_{\mathrm{DS}}}
        = \kappa\,\mathcal{C}\,m_\chi c^2 .
    \label{eq:Tvir}
\end{equation}
This assumes that the final contraction takes place on the free-fall time of the star, much shorter than any cooling time, so the energy released in the last stage of the collapse is retained as heat similar to the mechanism of a newly born neutron star \cite{Duncan1986}. The coefficient $\kappa$ measures the retained component of the initial thermal energy inside the stellar core of the newly formed DS. Using the compactness $\mathcal{C}=0.124$ and $\kappa\simeq 1/5$ for a uniform sphere, the virial relation gives the birth temperature $T_0\simeq 24.8~\mathrm{MeV}$, or $2.88\times10^{11}~\mathrm{K}$ for a DM of mass $m_\chi=1$ GeV, for which Eq.~\ref{eq:lambda} gives $\lambda=4\pi$. Gravitational cooling may eject part of this energy from the stellar envelope \cite{Seidel:1993zk} by an amount which we cannot fix from first principles. In the discussion that follows, this will be incorporated as a parametrized, conduction-limited heat loss in the thermal evolution of the star.

Unlike ordinary stars, DSs do not return their constituent material to the surrounding medium through late stage explosions. The DM trapped inside them therefore remains confined to these compact objects rather than being recycled into the diffuse DM component. As a result, the cosmological abundance of DSs is expected to grow with time and at any instant it is fixed by the details of the formation history of DSs. In the analysis that follows, we remain agnostic about the origin of the DSs and assume only that the microscopic theory of their formation produces a stable DS with a hot birth. We parametrize the unknowns of the formation by the birth temperature $T_0$ and the present-day DS fraction $f_{\rm DS}$, on which we derive phenomenological limits.
%
%

\section{Baryonic matter capture}
\label{sec:Baryon_capture}
As the compact dark stars wade through the galactic halo, they gravitationally focus ambient protons from neighboring hydrogen clouds onto the stellar interior. A sizable interaction between the dark sector and the protons may lead to a capture through single or multiple scattering of protons within the star.

As expected, the capture rate scales linearly with the ambient proton number density, $n_{p}$. Assuming a  Maxwell-Boltzmann velocity distribution of protons with a velocity dispersion $\bar{v}$, and relative velocity $v_s$, the impact parameter can be written as $b_{\mathrm{max}}(v) = R_{\mathrm{DS}}\sqrt{1 + v_{\mathrm{esc}}^2/v^2}$ \cite{Gould:1987ir,Kamenetskaia:2022lbf}, where the escape velocity is given by $v_{\mathrm{esc}}^2 = 2\mathcal{C}c^2$. Any incident proton within this impact parameter will be captured, provided the scattering cross section is sufficiently strong ($\sigma_{\chi p} \gtrsim m_\chi R_{\mathrm{DS}}^2/M_{\mathrm{DS}} \simeq 4 \times 10^{-46}$~cm$^2$ for $m_\chi=1$~GeV). This sets an upper limit on the capture of protons, given by the geometric capture rate \cite{Kamenetskaia:2022lbf}:%
\begin{align}
    C_{\rm geo} \simeq 5.3 \times 10^{20}\,\mathrm{s}^{-1}\,\lambda
      \left( \frac{1\,{\rm GeV}}{m_\chi} \right)^{4}
      \left( \frac{n_{p}}{10^{-3}\,\mathrm{cm}^{-3}} \right)
      \left( \frac{v_s}{10^{-3}c} \right)^{-1} \mathrm{erf}\left(\sqrt{\frac{3}{2}}\frac{v_s}{\bar{v}}\right) ,
    \label{eq:Cgeo}
\end{align}
this yields $C_{\rm geo}\simeq 6\times10^{21}$~s$^{-1}$ for $m_\chi=1$~GeV, $\lambda=4\pi$ and $v_s=\bar v=10^{-3}c$, assuming the ISM proton density to be $n_{p}=10^{-3}~\rm cm^{-3}$. Since DSs trace the DM, they reside in virialised haloes, whose gas has a mean overdensity $\Delta\simeq200$ with respect to the critical density $\rho_c(z)$~\cite{Barkana:2000fd}. This gives $n_{p}\simeq10^{-3}~{\rm cm^{-3}}$ averaged over the formation history, while the present-day Milky Way corona has $n_{p}\approx10^{-4}$--$10^{-5}~{\rm cm^{-3}}$~\cite{Miller:2015}. The capture rate, and hence the bound, depends only on the product $(C/C_{\rm geo})\,n_{p}$, so the benchmarks $C_{\rm geo}/10$ and $C_{\rm geo}/100$ considered in the following analysis are equivalent to geometric capture in gas of density $10^{-4}$ and $10^{-5}~{\rm cm^{-3}}$, below the formation-epoch estimate and within the present-day halo range.

With a birth temperature of the DSs $T_0\sim 10^{11}$ K, a fraction of the captured protons possess sufficient energy to escape from the star via Jeans evaporation. We incorporate this evaporation in the evolution of the captured proton number, $N_p$, given by
\begin{equation}
    \frac{dN_p}{dt} = C - \Gamma_p(T)N_p ,
    \label{eq:Np}
\end{equation}
where $C$ is the proton capture rate and $\Gamma_p$ is the escape rate of protons. The escape rate can be estimated using Jeans evaporation formulation, calculated by integrating the high velocity tail of MB distribution of protons above the escape velocity \cite{Johnson:2013zna}. For a uniform spherical proton core of radius $r_{\rm th}$, the escape rate per proton is
\begin{equation}
    \Gamma_p(T)= \frac{3}{r_{\rm th}}\frac{v_p}{2\sqrt{\pi}}(1+x_p)e^{-x_p}~~,
\end{equation}
where $v_p$ is the most probable velocity and $x_p$ is the effective Jeans parameter, given by
\begin{equation}
    v_p=\sqrt{\frac{2k_BT}{m_p}} ,\qquad  x_p = \frac{\mathcal{C}m_p c^2}{2k_B T}\Bigg(\frac{3}{2}-\frac{r_{\rm th}^2}{2R_{\mathrm{DS}}^2}\Bigg)~.
\end{equation}
The accreted protons thermalize with the background condensate and settle within a characteristic thermal radius
\begin{equation}
 	r_{\rm th}(T) = \sqrt{\frac{15 k_B T}{4\pi G \rho_{\mathrm{core}} m_p}}
\end{equation}
As the protons are captured and build up the positively charged core, Coulomb attraction and Debye screening attract ambient electrons from the neutral ISM until the star is globally neutral, $N_e(t) = N_p(t)$. Both the electrons and protons share the thermal volume $\frac{4}{3}\pi r_{\rm th}(T)^3$. In the numerical implementation, the captured proton distribution has been weighted by the metric potential $\sqrt{g_{00}}$ and integrated over the proper volume. Both the effective radius of the proton core and the proton escape rate are derived from this distribution~\cite{Colpi:1986ye}.

A critical assumption in our framework is that the captured protons rapidly thermalize with the stellar interior. Following the energy-loss rate for protons scattering within a dense DM core \cite{Kouvaris:2010jy}, the total thermalization time ($t_{\mathrm{therm}}$) is the sum of the initial gravitational capture phase and the subsequent kinetic equilibration phase. For example, at geometric capture with $m_\chi=1$ GeV, the time spent at both the phases $\sim10^{-4}$~sec \cite{Kamenetskaia:2022lbf}. Thus the thermalization time is drastically shorter compared to the internal cooling age of the DS, which is $\sim10^6$ years. The captured protons and the electrons are expected to quickly thermalize upon capture and rapidly settle within the thermal radius $r_{\rm th}(T)$.
%
%
\section{Thermal evolution of the star}
\label{sec:Thermal_evolution}
The thermal energy stored within the newly born, hot dark star is subsequently radiated within $\lesssim 10^8$ years. We categorize the cooling mechanisms of the DS into three broad classes, viz. (i) $L_\gamma$ is the luminosity of bremsstrahlung photons from the captured protons, (ii) $L_\chi$ quantifies the heat loss due to DM escape from the stellar envelope and (iii) $L_D$ captures any other remnant dark radiation. In terms of these three cooling mechanisms, the thermal evolution of a DS is given by
\begin{equation}
	C_v(T)\,\frac{dT}{dt} = -\big[L_\gamma(T,N_p) + L_{\chi}(T) + L_D(T) \big] ,
    \label{eq:cooling}
\end{equation}
where $t$ is the internal age of the DS and $C_v$ is the heat capacity of the DM. For a condensate of $N_\chi$ particles in a volume $V$, the thermal excitations below the critical temperature $T_c$ are those of an ideal Bose gas or, at lower temperature, Bogoliubov phonons dominate the heat capacity. We take the smaller of the two possibilities to determine the $C_v$ below $T_c$ and beyond this temperature we assume that the DM behaves as a classical gas \cite{Kamenetskaia:2022lbf, Ferrer:2021vuy}
\begin{equation}
    C_v(T)=
    \begin{cases}
        \text{Min}\!\Big[\dfrac{15}{4}\dfrac{\zeta(5/2)}{\zeta(3/2)}\,N_\chi\Big(\dfrac{T}{T_c}\Big)^{3/2},\;
        \dfrac{2\pi^2}{15}\dfrac{T^3}{c_s^3}\,V\Big], & T<T_c ,\\[2.5ex]
        \dfrac{3}{2}\,N_\chi , & T>T_c ,
    \end{cases}
    \label{eq:heat_capacity}
\end{equation}
where $c_s$ is the local sound speed and can be extracted from the EOS introduced in Sec.~\ref{sec:DS_formation}. In the numerical implementation we apply Eq.~\ref{eq:heat_capacity} locally, with $T_c= 2\pi/m_\chi\left[
    n_\chi/\zeta(3/2)\right]^{2/3}$ following the density profile of the star, since the condensate in a self-gravitating boson star is not uniform~\cite{Harko:2011dz}.

A brief discussion about the different contributions to the temperature evolution is now in order. The hot, dense plasma of captured protons and electrons emits ordinary photons primarily via thermal bremsstrahlung. The absorption coefficient for a photon of energy $\epsilon$ is given by \cite{Rybicki1979,Gould1980,Kamenetskaia:2022lbf}:
\begin{equation}
    \mathcal{A}_\epsilon(T) = \frac{16\pi^2}{3} \left(\frac{2\pi}{3}\right)^{1/2} \frac{\alpha^3}{m_e^2} n_e n_p \left(\frac{m_e}{T}\right)^{1/2} \frac{1 - e^{-\epsilon/T}}{\epsilon^3} g_{f\!f}(\epsilon, T) ,
    \label{eq:absorption_coeff}
\end{equation}
where $\alpha$ is the fine-structure constant, $n_e = n_p$ is the number density of the thermalized electrons and protons set by Eq. \ref{eq:Cgeo} and \ref{eq:Np}, and $g_{f\!f}(\epsilon, T)$ is the velocity-averaged Gaunt factor \cite{Rybicki1979}. The radiation emerging from the thermalized proton bremsstrahlung can be modeled as a blackbody distribution function modulated by the optical depth. The observable luminosity from the surface of the thermal core can be written as
\begin{equation}
    L_\gamma(T, t) = \frac{r_{\rm th}^2}{\pi^2} \int_0^\infty \frac{\epsilon^3}{e^{\epsilon/T} - 1} \left( 1 - e^{-\tau(\epsilon)} \right) \diff\epsilon~,
    \label{eq:Lgamma}
\end{equation}
where $\tau$ is the optical depth defined as $\tau(\epsilon) = r_{\rm th} \mathcal{A}_\epsilon$. We find that for a  DM mass $m_\chi=1$ GeV, the thermal radius of the baryonic core is $r_{\rm th}\sim 0.6$ km and approximately contains $2\times10^{35}$ captured protons at the bremsstrahlung flash, which results in an optical depth $\tau\sim 10^{-10}$ at $\epsilon\sim k_BT$. This implies a free propagation of the bremsstrahlung photons across the stellar interior. The gravitational redshift of the emitted photons is neglected; it is expected to shift the emitted spectrum to lower energies and will marginally weaken the bounds presented here. The DS is not expected to have a large $e^+e^-$ abundance \cite{Svensson:1982ia}. Consequently the pair annihilation contribution is only a fraction of the bremsstrahlung luminosity. The annihilation of electron-positron plasma to neutrinos is suppressed both by the weak interaction cross section $(\sigma_{e^+e^-\rightarrow\nu\bar{\nu}}\sim10^{-40}~~\mathrm{cm}^2)$  and  the reduced positron fraction in thermal equilibrium. This makes the neutrino luminosity insignificant.

Next, we focus on the heat loss due to direct DM escape from the stellar envelope. At finite temperature, a repulsive Bose gas consists of a condensate surrounded by a thermal cloud, where the density falls below the critical value \cite{Slepian:2011ev}. Based on this, we consider a gaseous atmosphere of the DS from which, the thermal escape of DM is controlled by the parameter $x\equiv \mathcal{C}\,m_\chi c^2/k_B T$. For a newly formed DS this gives $x\simeq 1/\kappa=5$, independent of $m_\chi$  and may be contrasted with degenerate neutron star, where $x\sim 10^5$--$10^6$. This implies an expected outflow of the DM particles via evaporation and formation of thermal winds. During the hot young phase of evolution, DM particles of the degenerate core generate outward pressure on the less energetic envelope, through frequent collisions. This compels a portion of the DM particles in the envelope to escape forming a wind, similar to the phenomenon of the solar wind from the corona. This wind loss is limited by the rate of heat conduction in the stellar core and we parametrize the wind luminosity as
\begin{equation}
    L_{w}(T)=\xi\,\frac{8\pi}{3}\,R_{\rm DS}\,\kappa_{\rm th}(T)\,T
    \label{eq:Lwind}
\end{equation}
where, $\kappa_{\rm th}$ is the thermal conductivity of the degenerate core, expressed in terms of the DM self-scattering cross section as $\kappa_{\rm th}=(75/64)(k_B/\sigma_{\chi\chi})\sqrt{\pi k_BT/m_\chi}$ and $\xi$ is the wind efficiency parameter, which we treat as a free parameter. As the stars cool down, the collisions that transfer energy from core to envelope become less effective.
However, highly energetic particles in the envelope from the tail of the MB distribution can muster enough energy to escape from the star via the well known Jeans evaporation. The corresponding luminosity can be written as
\begin{equation}
    L_{\rm J}(T) = \frac{4\pi R_{\rm DS}\,x}{\sigma_{\chi\chi}}\,\frac{v_0}{2\sqrt{\pi}}\,k_BT\,(x^2+2x+2)\,e^{-x} ,
    \qquad v_0=\sqrt{2k_BT/m_\chi} .
    \label{eq:Lev}
\end{equation}
where $\sigma_{\chi\chi}$ is the DM self-scattering cross section and $v_0$ is the most probable velocity of DM particles. We combine the heat loss by wind and Jeans evaporation together,
\begin{equation}
   L_\chi(T)=L_{\rm J}(T)+L_{\rm w}(T)\left(1-e^{-\Lambda}\right)~~,~\qquad \Lambda=n_R e^{-x}\sigma_{\chi\chi}R_{\rm DS}
    \label{eq:Lchi}
\end{equation}
where $\Lambda$ controls the relative timescale of dominance for the two heat loss mechanisms, and $n_{R}\propto T^{3/2}$ is the critical DM number density at the onset of BEC. Due to an exponential sensitivity to the temperature, $\Lambda$ is heavily suppressed as the star cools down, signaling a shift of dominance in $L_{\chi}$ from wind loss to Jeans evaporation.

Apart from the energy loss via photon emission or DM ejection, we can envisage additional cooling due to dark radiation. This may be identified as a weakened remnant of the initial cooling mechanism responsible for the DS formation. Remaining agnostic about the microscopic physics, we model the dark luminosity in terms of the dark loss timescale $t_D$ given by\footnote{In the case of a massive dark photon, as considered in \cite{Kamenetskaia:2022lbf}, this luminosity will include a Boltzmann suppression factor $e^{-m_{\gamma^\prime}/T}$.}
\begin{equation}
    L_D(T)=\frac{U(T_0)}{t_D}\left(\frac{T}{T_0}\right)^{4} ,
    \label{eq:dark_loss}
\end{equation}
where $U(T_0)$ is the total heat reserve of the star and $t_D$ is the time in which this entire heat reserve would be drained by the dark-radiation channel alone; it is treated as a free parameter in our study.

\begin{figure}[t]
    \centering
    \includegraphics[width=0.9\columnwidth]{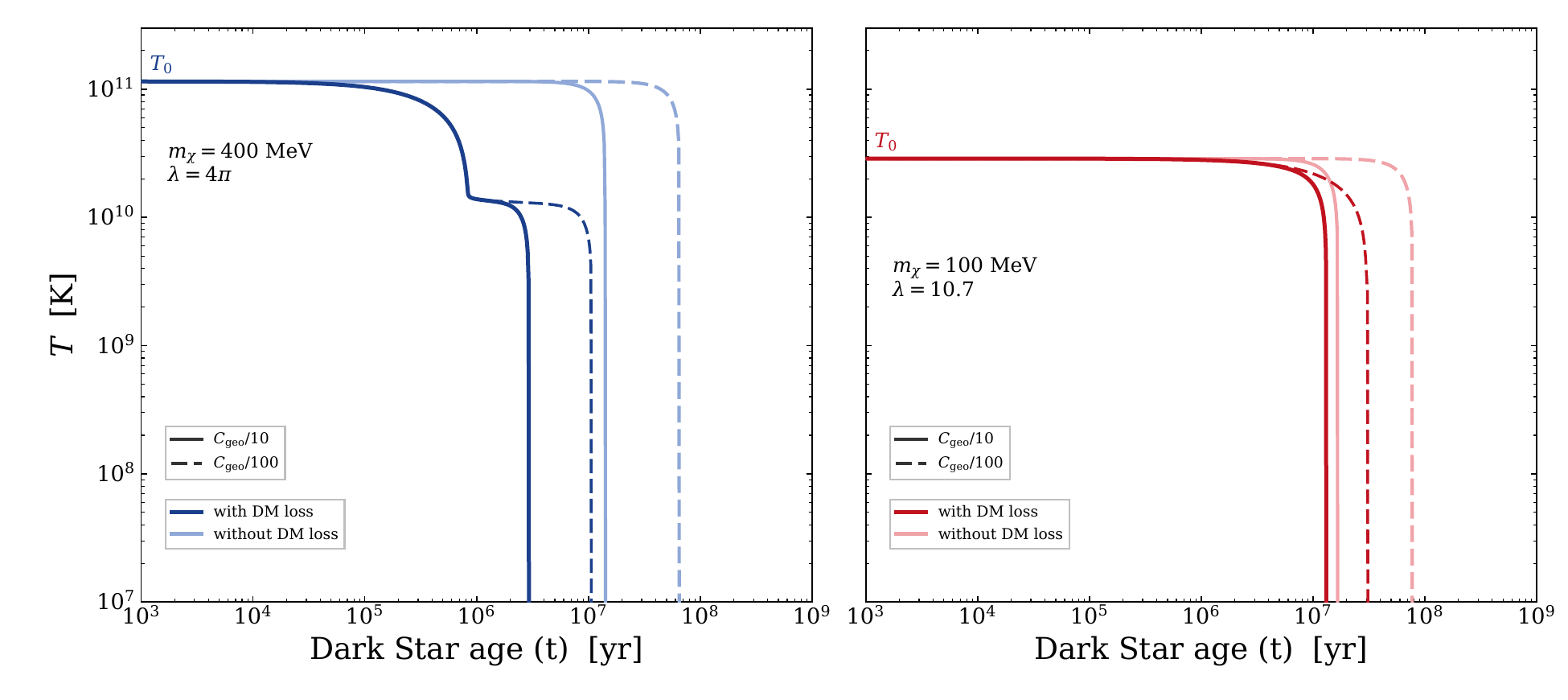}
    \caption{Thermal evolution of the DS core temperature $T$ against internal age $t$ for a DM mass of $m_\chi = 400$~MeV (left) and $m_\chi = 100$~MeV (right), with $\xi=1$. The DM self-coupling values are taken to be $\lambda=4\pi~(10.7)$ for the left (right) panel. The initial temperature $T_0$ is given by Eq.~\ref{eq:Tvir}, i.e.\ $T_0\simeq1.15\times10^{11}$~K ($2.9\times10^{10}$~K) for $m_\chi=400$ (100)~MeV. Results are shown for two distinct proton capture rates: $C_{\rm geo}/10$ (solid lines) and $C_{\rm geo}/100$ (dashed lines). The plots without the DM loss are shown in lighter shade for reference.}
    \label{fig:temp_evol}
\end{figure}

In Fig.~\ref{fig:temp_evol}, we plot the thermal evolution of a benchmark DS following Eq.~\ref{eq:cooling}. For this plot, we assume there is no heat loss via dark radiation ($L_D=0$) and set the wind efficiency parameter to be $\xi=1$. We take the values of DM self-couplings, $\lambda = 4\pi~(10.7)$ for $m_{\chi}=400$ MeV (100 MeV). For $m_{\chi}=400$ MeV, the DM escape dominates the heat loss at the beginning. Subsequently, both wind and Jeans evaporation become subdominant and the remaining heat is radiated by bremsstrahlung photons. Although the photons keep radiating throughout the entire proton capture era, it effectively drain the most energy from the star at bremsstrahlung runaway. For the lighter DM mass, $m_{\chi}=100$ MeV, depicted in the right panel of Fig.~\ref{fig:temp_evol}, the temperature profile does not show a distinct intermediate cooling phase during the takeover from DM wind to bremsstrahlung photons. This can be understood from the mass dependence of the wind cooling rate, $L_w/C_v\propto \lambda^{-3}m_\chi^4$, evaluated at the same $T/T_0$ ratio. For the two benchmark masses and their corresponding self-couplings, this ratio is smaller by a factor of $6\times10^{-3}$ for $m_\chi=100$ MeV. Thus, the wind is considerably less effective at removing thermal energy in this case. As a result, the wind cannot produce a substantial drop in temperature. The star therefore remains close to its initial temperature until the bremsstrahlung runaway sets in, when the photons carry away most of the remaining thermal energy. We also show the temperature evolution without the DM loss from the stellar envelope in the lighter shade for comparison.


\section{Cosmological distribution of Dark Stars}
\label{sec:DS_distribution}

The temperature evolution of a DS depicted in Fig.~\ref{fig:temp_evol} indicates that the emission of high-energy photons is confined to a brief epoch in the star's internal age. We integrate the energy emission rate density over the cosmic line-of-sight distance, taking into account the redshift during propagation and time dilation.

Additionally, we need to sum over all the transient sources in an FLRW background, which takes care of the Hubble expansion. The observed photon number flux per unit energy at $E_0$ per unit solid angle can be written as \cite{Dwek:2012nb}:
\begin{equation}
E_0^2 \frac{d\Phi}{dE_0 d\Omega} = \frac{c}{4\pi} \int_0^{z_{\rm cut}} \frac{dz_e}{H(z_e) (1+z_e)^2}e^{-\tau_{\rm IGM}(z_e)} \Bigg[E_{\gamma}^2 \frac{dQ_{\gamma}}{dE_{\gamma}}(z_e)  \Bigg]~~,
\label{eq:redshift_integration}
\end{equation}
where $z_e$ is the emission redshift, $H(z_e)$ is the Hubble expansion rate at $z_e$ and $c$ is the speed of light. The factor $e^{-\tau_{\rm IGM}}$ accounts for the attenuation of photon flux due to Thomson scattering by electrons in the intergalactic medium (IGM), can be expressed as \cite{Griffiths:1998dt}
\begin{equation}
	\tau_{\rm IGM}(z) = \sigma_T c n_{e}\int_{0}^{z}\frac{(1+z^\prime)^2}{H(z^\prime)}dz^\prime~~,
\end{equation}
where $\sigma_T$ is the Thomson scattering cross section and $n_e$ is the electron density in the IGM. The term $E_{\gamma}^2 dQ_{\gamma}/dE_{\gamma}(z_e)  $ represents the energy emission rate per unit co-moving volume, in the rest frame of the star at the time of emission. In order to obtain the contribution of individual bursts from a population of such DSs, we integrate over this term to determine the diffuse flux.  The left-hand side of Eq.~\ref{eq:redshift_integration} represents the spectral energy distribution, expressed in terms of the present day observed photon energy $E_0$. The integration has been truncated at $z_{\rm cut}=20$, since the DS distribution falls steeply with redshift and the contribution from $z>20$ smaller than $10^{-5}$ of the total flux. 

The energy emission rate depends on both the star formation rate in a galaxy as well as the spectral luminosity of a single star. As discussed in Sec.~\ref{sec:Thermal_evolution} and also evident from Fig.~\ref{fig:temp_evol}, the energy of the emitted photons depends on when the photon flash occurs during the star's lifetime. The luminosity of a DS depends on its internal age $t$, defined as the proper time elapsed since its formation, $t(z_f,z_e)=\tilde{t}(z_e)-\tilde{t}(z_f)$, where $\tilde{t}(z)$ is the cosmic time at redshift $z$ and $z_f$ is the redshift of formation.  The energy emission rate can then be written as a sum over the co-moving star formation rate per unit co-moving volume ($\mathcal{R}_{\mathrm{DS}}$), multiplied by the spectral luminosity $(dL/dE)$ of a single star \cite{Raffelt:2011ft}:

\begin{equation}
E_{\gamma}^2 \frac{dQ_{\gamma}}{dE_{\gamma}}(z_e) = \int_0^{t_{\mathrm{max}}(z_e)} dt \, \mathcal{R}_{\mathrm{DS}}\big(z_f(t, z_e)\big) \left[ E^2 \frac{dL}{dE}(t) \right],
    \label{eq:comoving_emissivity}
\end{equation}
where $t_{\mathrm{max}}(z_e)=\tilde{t}(z_e)-\tilde{t}(z_{\rm cut})$ spans from the time of emission back to the earliest allowed formation redshift $z_{\rm cut}$. The photon flash occurs at an internal age $t \lesssim 10^8$~yr as shown in Fig.~\ref{fig:temp_evol}, much shorter than $\tilde{t}(0)-\tilde{t}(z_{\rm cut})\simeq 13.6$~Gyr. Hence nearly all DSs formed after $z_{\rm cut}$ have flashed by today; the few that have not ($\lesssim 0.2\%$) contribute to Eq.~\ref{eq:comoving_emissivity} only through their pre-flash luminosity $dL/dE(t)$.  Here $\mathcal{R}_{\mathrm{DS}}(z)$ is the comoving number formation rate of DSs in $\mathrm{cm}^{-3}\,\mathrm{s}^{-1}$, which we assume follows the same distribution as ordinary stars, written as \cite{Madau:2014bja}
\begin{equation}
    \mathcal{R}_{\mathrm{DS}}(z) = \mathcal{R}_0\,\psi(z), \qquad
    \psi(z) = \frac{(1+z)^{2.7}}{1+[(1+z)/2.9]^{5.6}},
    \label{eq:formation_rate}
\end{equation}
with $\psi$ the dimensionless Madau-Dickinson shaped history. $\mathcal{R}_0$ can be normalized with the present day DS mass fraction as \cite{Kanodia:2026hze}
\begin{equation}
    \mathcal{R}_0 =
    \frac{f_{\mathrm{DS}}\,\rho_{DM}/M_{\mathrm{DS}}}
    {\displaystyle \int_0^{z_{\rm cut}} \frac{\psi(z)}{(1+z)H(z)}dz},
    \label{eq:formation_normalization}
\end{equation}
 The fraction of DM contained in the form of DS is defined as the ratio of DM abundance contained within the DSs ($\Omega_{\rm DS}$) and the total DM abundance ($\Omega_{\rm DM}$), \textit{i.e.} $f_{\rm DS}=\Omega_{\rm DS}/\Omega_{\rm DM}$.

\begin{figure}[t]
    \centering
    \includegraphics[width=0.65\columnwidth]{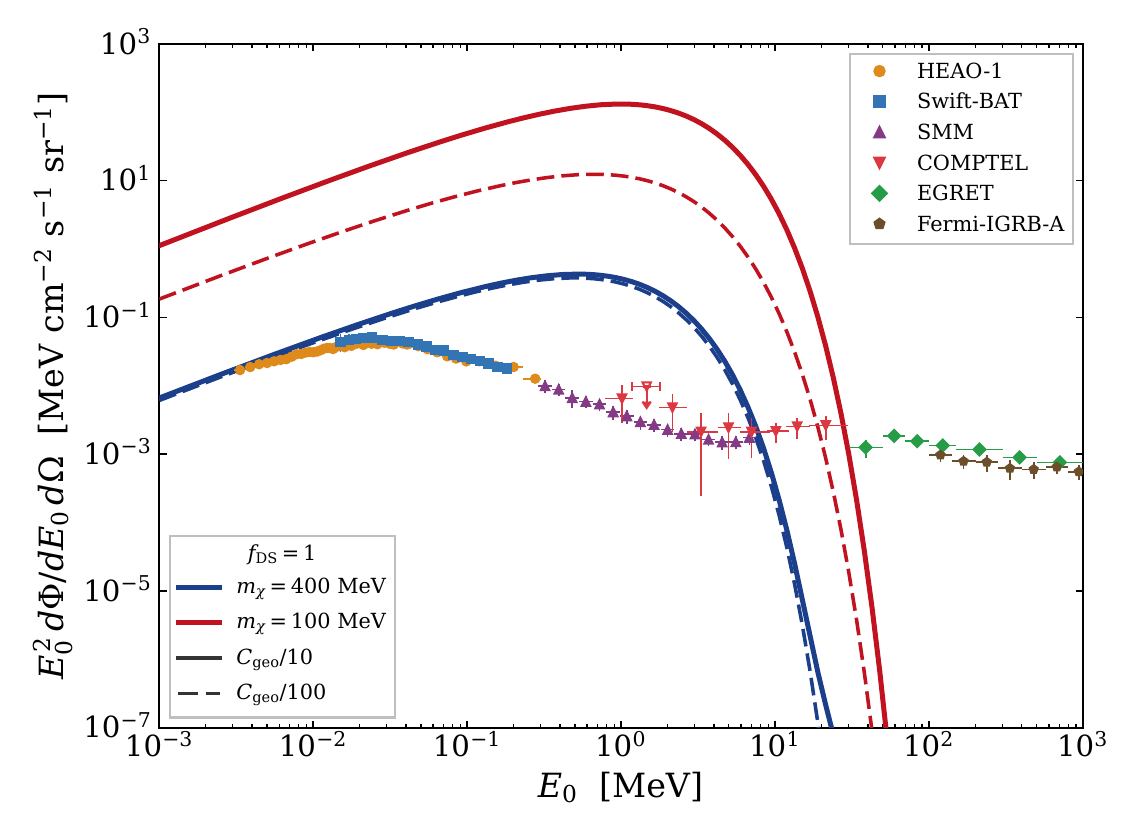}
    \caption{Predicted diffuse extragalactic photon flux from DS population is plotted against the observed photon energy, $E_0$. The blue and red lines indicate lines for DM mass $m_{\chi}=400$MeV and 100 MeV respectively. The DS fraction $f_{\rm DS}=1$ and the wind efficiency parameter, $\xi=1$. The capture rates for these lines are $C_{\rm geo}/10$ (solid lines) and $C_{\rm geo}/100$ (dashed lines). The following observational survey data are shown : HEAO-1 (orange), Swift/BAT (blue), SMM (violet), COMPTEL (red), EGRET (green) and Fermi-LAT (brown). See text for details.  }
    \label{fig:EGB_flux}
\end{figure}

The spectral luminosity $dL/dE(t)$ in Eq.~\ref{eq:comoving_emissivity} is obtained from the thermal evolution of a single DS, with $t$ the internal age of the DS. We solve Eq.~\ref{eq:cooling} for the core temperature $T(t)$, using the heat capacity in Eq.~\ref{eq:heat_capacity}, the photon, DM-escape and dark-radiation luminosities in Eqs.~\ref{eq:Lgamma}, \ref{eq:Lchi} and \ref{eq:dark_loss}, together with the captured proton number $N_p(t)$ from Eq.~\ref{eq:Np}. The photon spectrum emitted at internal age $t$ is then given by Eq.~\ref{eq:Lgamma}. The diffuse flux from DSs is plotted as a function of the observed photon energy $E_0$ in Fig.~\ref{fig:EGB_flux} for benchmark DM masses $m_{\chi}=400$ MeV and 100 MeV. The proton capture rate is kept below the geometric limit at $C_{\rm geo}/10$  and $C_{\rm geo}/100$, indicated by solid and dashed lines respectively. The DS parameters are taken accordingly as in Fig.~\ref{fig:temp_evol}. The DS fraction $f_{\rm DS}$ and the wind efficiency parameter $\xi$ are both set to 1, and the dark luminosity $L_D$ is set to zero.

We compare the predicted flux with the X-ray and $\gamma$-ray data compiled by Ref.~\cite{Essig:2013goa} from six surveys covering 3~keV--820~GeV: HEAO-1 ($3$-$300$~keV) \cite{Gruber:1999yr}, Swift/BAT ($15$-$200$~keV) \cite{Ajello:2008xb}, SMM ($0.3$-$7$~MeV) \cite{Watanabe1997}, COMPTEL ($0.8$-$30$~MeV) \cite{Weidenspointner2000}, EGRET ($30$~MeV-$50$~GeV) \cite{Strong:2004ry} and Fermi-LAT ($0.1$-$820$~GeV) \cite{Fermi-LAT:2014ryh}. These observational data are shown in Fig.~\ref{fig:EGB_flux} with 1$\sigma$ error bars. The horizontal bars indicate the bin widths.

We see from Fig.~\ref{fig:EGB_flux} that, for the capture rate $C_{\rm geo}/10$, the spectrum peaks at $E_0\simeq 0.5$~MeV for $m_{\chi}=400$~MeV and shifts to $E_0\simeq 1$~MeV for $m_{\chi}=100$~MeV. In this region, the predicted flux experiences the strongest constraint from SMM. To satisfy the observational limits, the DS fraction must be reduced, which scales down the predicted flux proportionally. Requiring the photon flux to stay within $2\sigma$ of the measured data, the bound on the DS fraction becomes $f_{\rm DS}\lesssim 3\times10^{-5}$ for $m_\chi=100$~MeV and $f_{\rm DS}\lesssim 1.5\times10^{-2}$ for $m_\chi=400$~MeV. COMPTEL and HEAO-1 give the next strongest constraints and Swift/BAT a weaker one, while EGRET and Fermi-LAT give none.

Galactic DSs within the Milky Way would also contribute to the galactic component of X-ray emission. Although the contribution in the photon flux from the galactic population of DSs could be comparable with its extragalactic counterpart, this is subject to several uncertainties including DM halo distribution and DS formation rate. Moreover, the galactic signal would be anisotropic and would need to be distinguished from the diffuse astrophysical foregrounds. In the present work, we focus on the more robust extragalactic contribution and derive our constraints by comparing the predicted signal with measurements of the isotropic X-ray background.
%

\section{Constraints from the diffuse X-ray and  $\gamma$-ray background}
\label{sec:EG_spectrum}
In this section, we present our bounds on the dark star fraction from the diffuse background, following the procedure laid out in the previous section. We also translate the corresponding bounds from microlensing studies.

To determine the parameter space allowed by the observational data, we proceed as follows. For each choice of DM mass and capture rate, we first calculate the extragalactic photon flux as a function of the observed photon energy, as illustrated in Fig.~\ref{fig:EGB_flux}. The predicted flux is then rescaled by the DS fraction, $f_{\rm DS}$, which determines the overall normalization of the DS population. Requiring the predicted flux to remain below the observational upper limit, defined by the $2\sigma$ upper range of the measured intensity in each energy bin, we obtain the limiting DS fraction as
\begin{equation}
    f_{\mathrm{DS}}^{\mathrm{limit}}(m_\chi) = \min_{s,\,i} \left[ \frac{\Phi_i^{\mathrm{observed}}(s) + 2\sigma_i(s)}{\Phi_i^{\mathrm{predicted}}(m_\chi, f_{\mathrm{DS}}=1)} \right] ,
    \label{eq:envelope}
\end{equation}
where $s$ labels the different observational surveys and $i$ denotes the corresponding energy bins. We consider the DM mass range $m_\chi\in[10^{-2},0.5]$ GeV. In this work, we compare the predicted DS flux with the entire observed diffuse background, without subtracting the contribution from known astrophysical sources. This provides a conservative constraint, since a substantial part of the observed background is already known to arise from astrophysical processes \cite{Ueda:2014tma,Gilli:2006zi,NuSTAR:2015jek,Churazov:2006bk}. A more aggressive constraint could be obtained by accounting for these astrophysical contributions, and comparing the predicted photon flux from DSs with the residual uncertainty in the observed background.

\begin{figure}[htb!]
    \centering
    \includegraphics[width=0.98\columnwidth]{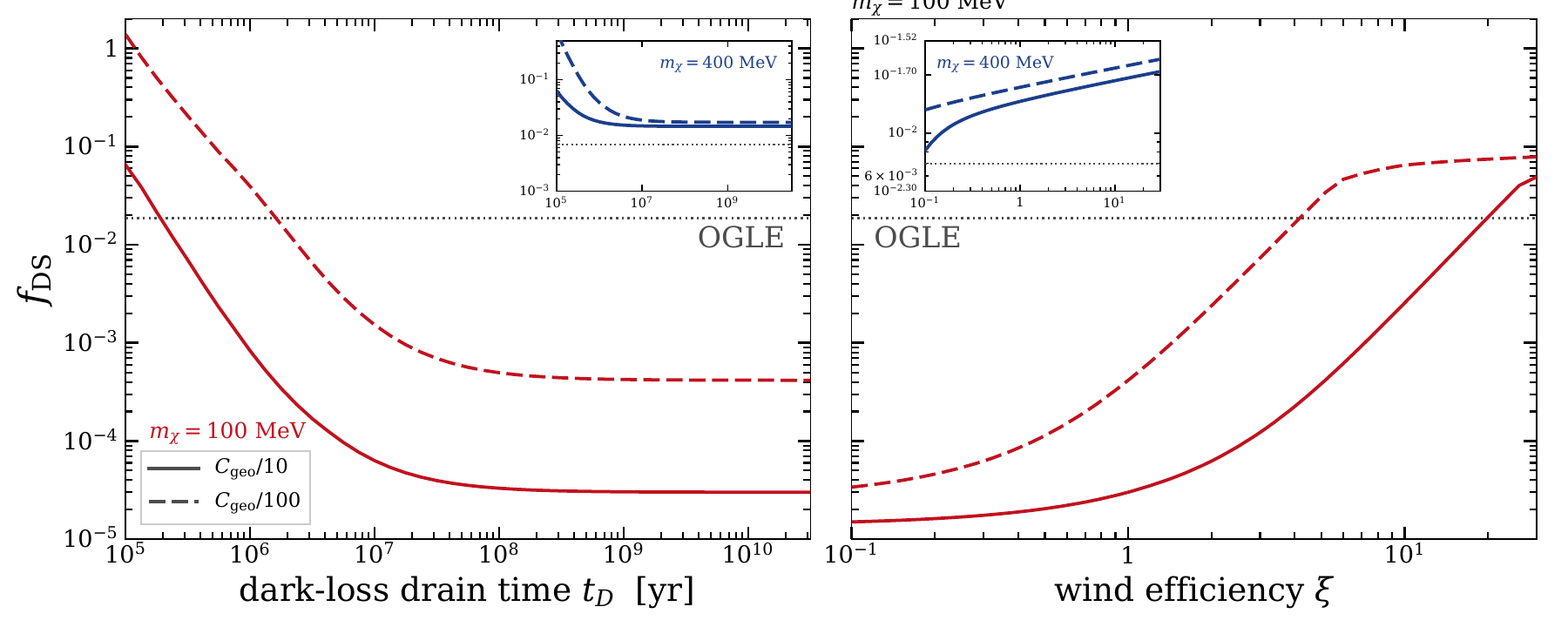}
    \caption{(\textit{left}) The bound on DS fraction, $f_{\rm DS}$, from the diffuse X-ray and $\gamma$-ray observations   is shown against dark radiation loss timescale, $t_D$, for $m_{\chi}=100$ MeV and for $m_{\chi}=400$ MeV in the inset. The solid and the dashed lines indicate the proton capture rates $C_{\rm geo}/10$ and $C_{\rm geo}/100$, respectively. The dotted line indicates the bound from OGLE. (\textit{right}) The bound on $f_{\rm DS}$ is shown for the variation of the wind efficiency parameter, $\xi$. All the other conventions are same as the left plot.
    }
    \label{fig:parameter_space_2}
\end{figure}

In Fig.~\ref{fig:temp_evol} and Fig.~\ref{fig:EGB_flux} we set $L_D=0$, which corresponds to $t_D\rightarrow\infty$ in  Eq.~\ref{eq:dark_loss}, and the wind efficiency parameter in  Eq.~\ref{eq:Lwind} was set to $\xi=1$. Here we study the impact of varying these two parameters in Fig.~\ref{fig:parameter_space_2}. For both plots, the solid and dashed lines indicate proton capture rates $C_{\rm geo}/10$ and $C_{\rm geo}/100$, respectively. The plots are shown for $m_{\chi}=100$ MeV, and the $m_{\chi}=400$ MeV case is shown in the inset. The microlensing bound from the OGLE survey is shown with the dotted line. In the left panel we  present the variation of the bound with the dark loss time scale $t_D$ setting the wind efficiency parameter $\xi=1.$  As expected, a shorter $t_D$, which indicates increased energy drain by dark radiation, reduces the heat available for ordinary photons. This reduces  the resultant extragalactic flux and thereby weakens the constraint from X-ray observations. As $t_D$ increases, the dark radiation loss is increasingly suppressed and beyond $t_{D}\gtrsim 10^8$ yr, this channel becomes subdominant, making the constraint independent of $t_D$.

In the right panel, we vary the wind efficiency parameter $\xi$, with the dark radiation loss switched off, $L_D=0$. A smaller $\xi$ implies that less of the initial heat is carried away by escaping DM particles, leaving more heat to be radiated as photons. This enhances the photon flux and strengthens the observational constraints. As $\xi$ increases, more heat is carried away by DM particles from the DS envelope, weakening the bounds.

\begin{figure}[htb!]
    \centering
    \includegraphics[width=0.98\columnwidth]{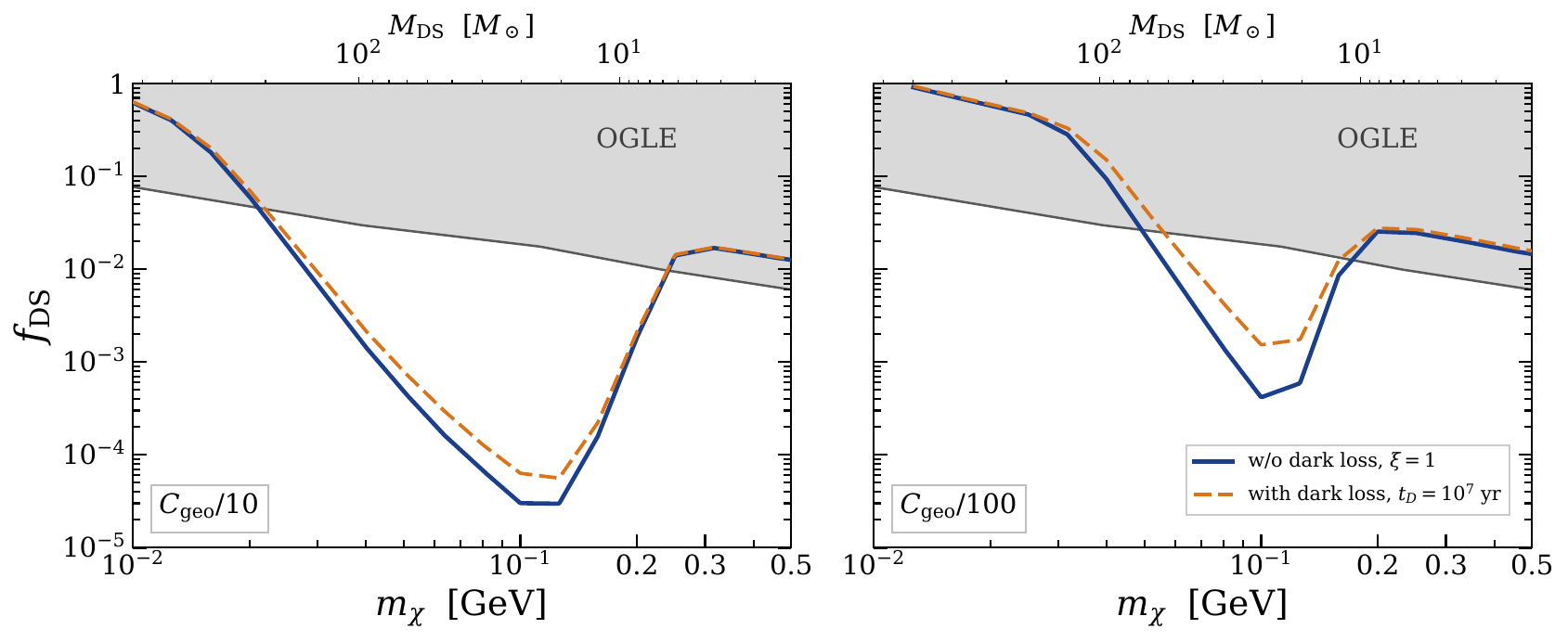}
    \caption{Constraints on $f_{\rm DS}$ as a function of DM mass for (\textit{left}) $C_{\rm geo}/10$ and (\textit{right}) $C_{\rm geo}/100$. The DM self-coupling $\lambda$ is fixed at its maximum allowed value, Eq.~\ref{eq:lambda}, and the wind efficiency parameter is $\xi=1$. The dashed line is plotted including the dark radiation loss with timescale $t_D=10^7$ years. The gray shaded region is excluded from OGLE microlensing bounds. See text for details.
    }
    \label{fig:parameter_space}
\end{figure}

The constraints on $f_{\rm DS}$ as a function of the DM mass are presented in Fig.~\ref{fig:parameter_space}. The left panel corresponds to the capture rate $C_{\rm geo}/10$, and the right panel to $C_{\rm geo}/100$.
These constraints are  obtained by  setting  the wind efficiency parameter $\xi=1$  and the DM self-coupling is fixed by Eq.~\ref{eq:lambda} for every DM mass. The solid line  represents   the constraints obtained assuming dark radiation  luminosity is subdominant. While the  inclusion of  dark loss with  energy-loss timescale $t_D=10^7$ yr  in Eq.~\ref{eq:dark_loss}, weakens the constraint  and is represented by  the orange dashed line.  The X-ray observations put the strongest constraint at $m_\chi\simeq 0.1$~GeV, where $f_{\rm DS}\lesssim 3\times10^{-5}$ for the capture rate $C_{\rm geo}/10$ and $f_{\rm DS}\lesssim 4\times10^{-4}$ for $C_{\rm geo}/100$. Including the dark-radiation loss weakens these bounds by factors of about $1.9$ and $3.7$, respectively.

Apart from the observational bounds from X-ray and $\gamma$-ray surveys, another relevant constraint comes from gravitational microlensing.  We can translate this bound to constrain the parameter space of Fig.~\ref{fig:parameter_space}.  The Einstein radius of a point lens of mass $M_{\rm DS}$ at a distance $D_L = D_S/2$ from the observer, for a source at distance $D_S$, is \cite{Croon:2020wpr}
\begin{equation}
	R_E \simeq 9\times10^{9}~{\rm km}\left(\frac{M_{\rm DS}}{30\,M_\odot}\right)^{1/2}\left(\frac{D_S}{62~{\rm kpc}}\right)^{1/2},
    \label{eq:RE}
\end{equation}
where we assume a source in the Small Magellanic Cloud, $D_S\simeq62$~kpc \cite{Mroz:2025xbl}; the choice $D_L=D_S/2$ maximizes $R_E$. Since the DS radius for our benchmark parameters, $R_{\rm DS}\sim10$--$10^{4}$~km over the mass range considered, is many orders of magnitude smaller than $R_E$, we treat DSs as point-like lenses and translate the OGLE limits on compact objects \cite{Mroz:2025xbl,Hawkins:2025mlo}. The region disfavored by microlensing observations is shown by the gray shaded region in Fig.~\ref{fig:parameter_space}. For the capture rate $C_{\rm geo}/10$ ($C_{\rm geo}/100$), the extragalactic photon flux constrains $f_{\rm DS}$ more strongly than OGLE for $0.02\lesssim m_{\chi}\lesssim 0.25$~GeV ($0.05\lesssim m_{\chi}\lesssim 0.2$~GeV).

%
%

\section{Conclusion}
\label{sec:conclusion}
In this work, we have studied the diffuse X-ray and $\gamma$-ray emission from a cosmological population of compact dark stars (DSs), focusing on photons produced by the capture of ambient protons. By following the thermal evolution of these stellar objects, we have examined how their initial heat is released through bremsstrahlung flashes and leveraged their collective contribution to the diffused spectrum to constrain the cosmological abundance of dark stars.

Captured protons thermalize with the stellar medium and produce photons through bremsstrahlung, while DM particles escape through conduction-limited winds and Jeans evaporation from the stellar atmosphere in addition to any dark-radiation loss surviving from the formation epoch. We obtain the diffuse extragalactic photon background by integrating the age-dependent emission from individual DSs over the assumed cosmological formation history.  The predicted spectrum peaks at $E_0\simeq 0.5$--$1$~MeV, where SMM provides the strongest constraint, followed by COMPTEL and HEAO-1. Requiring the DS generated diffuse spectrum remain below the $2\sigma$ upper range of the observed background, we find the strongest bound at $m_\chi\simeq0.1~{\rm GeV}$, $f_{\rm DS}\lesssim3\times10^{-5}$ for a proton capture rate $C_{\rm geo}/10$. We find that these limits are stronger than those from OGLE microlensing for DM mass $0.02\lesssim m_\chi\lesssim0.25~{\rm GeV}$.

%
%
\begin{acknowledgments}
The authors thank Shrihari Gopalakrishna, Debajit Bose and Harsh Aggarwal for useful discussions. SG acknowledges the support of a postdoctoral fellowship from IIT Kharagpur (Offer no. - IIT/PDF/2025/PH/23). The authors acknowledge assistance from Anthropic’s Claude with parts of the numerical analysis, presentation and proofreading of the manuscript.
\end{acknowledgments}

\bibliographystyle{JHEP}
\bibliography{references}

\end{document}